\documentclass[10pt]{article}
\usepackage[T1]{fontenc}
\usepackage[utf8]{inputenc}
\usepackage{lmodern}
\usepackage[margin=1.75cm,columnsep=0.65cm]{geometry}
\usepackage{graphicx}
\usepackage{booktabs}
\usepackage{multirow}
\usepackage{threeparttable}
\usepackage{tabularx}
\usepackage{makecell}
\usepackage{amsmath,amssymb}
\usepackage{microtype}
\usepackage{subcaption}
\usepackage[authoryear,round]{natbib}
\usepackage{xcolor}
\usepackage{xurl}
\usepackage[colorlinks=true,linkcolor=blue!45!black,citecolor=blue!45!black,urlcolor=blue!45!black]{hyperref}

\title{\bfseries The marks paradox: Undergraduate marks suggest gendered selection into PhD programs rather than scientific success}
\author{Maritza A. Lara-López\\[0.35em]
\small $^{1}$Departamento de Física de la Tierra y Astrofísica, Facultad de Ciencias Físicas,\\[-0.1em]
\small Universidad Complutense de Madrid, Madrid, Spain\\
\small $^{2}$Instituto de Física de Partículas y del Cosmos (IPARCOS), Facultad de Ciencias Físicas,\\[-0.1em]
\small Universidad Complutense de Madrid, Madrid, Spain\\[0.35em]
\small Correspondence: \href{mailto:maritzal@ucm.es}{maritzal@ucm.es}}
\date{}

\begin{document}

\twocolumn[
\begin{@twocolumnfalse}
\maketitle
\vspace{-1.5em}
\begin{center}
\begin{minipage}{0.94\textwidth}

\begin{abstract}
Undergraduate marks are widely used in decisions governing access to postgraduate research programs  and competitive early-career funding, implicitly treating them as indicators of future research potential. Yet evidence concerning their validity and gendered consequences remains limited. Two pre-existing datasets are analyze, an anonymous survey from members of the Spanish astronomical community, and de-identified final marks from two cohorts of Physics graduates at the Complutense University of Madrid. Bayesian analyzes reveal that women who progress from undergraduate studies to a PhD have  higher undergraduate marks than the general population of women graduates, whereas no comparable increase is observed among men, suggesting a gender-differentiated pattern compatible with selective progression at the transition into doctoral research. Researchers who later obtained highly competitive Ramón y Cajal fellowships  had moderately higher undergraduate marks than the overall population of PhD astronomers, irrespective of gender. By contrast, undergraduate marks showed no relationship with later scientific productivity, measured by peer-reviewed publications. 
These findings suggest that the role of undergraduate marks in progression through the academic pipeline differs by gender, while providing limited evidence that they predict subsequent scientific success. Greater scrutiny of undergraduate marks as research-assessment criteria is therefore warranted.
\end{abstract}
\smallskip
\noindent\textbf{DOI:} \href{https://doi.org/10.3389/frma.2026.2017618}{10.3389/frma.2026.2017618}
\end{minipage}
\end{center}
\vspace{0.8em}
\end{@twocolumnfalse}
]

\section{Introduction}\label{sec1}

The contemporary academic research landscape  relies heavily on early quantitative evaluation metrics to identify and select future researchers. 
From a research-assessment perspective, undergraduate marks, or similar metrics,  reflect previous academic performance. The central question, however, is whether the weight given to them in determining access to postgraduate programs is justified by their ability to predict later research outcomes.

Research on graduate admissions emphasizes that selection criteria should be evaluated not only for their predictive validity, but also for their potential bias and fairness across demographic groups \citep{Woo2023,Kurysheva2023}. Evidence from Physics and other graduate programs shows that heavy reliance on a small number of quantitative indicators can restrict access for underrepresented groups, while providing limited predictive value for degree completion and longer-term academic outcomes \citep{Miller2019,Feldon2024}. 

Undergraduate marks can influence access to postgraduate research training by determining eligibility or competitiveness for predoctoral funding. In Spain, marks do not directly determine admission to every PhD program, but they carry substantial weight in important national and regional funding schemes. In the 2026 call for the Formación de Profesorado Universitario (FPU) program\footnote{\url{https://www.aei.gob.es/ayudas-fpu-2026}}, for example, the applicant's academic trajectory, assessed through the final undergraduate mark, accounts for 75 of the 100 evaluation points, while the remaining 25 points assess the scientific quality and training environment of the host research team. Consequently, undergraduate marks can operate as an early research-career selection metric, shaping who obtains the funding needed to enter doctoral research programs.

In other academic systems, access to postgraduate research training relies heavily on quantitative academic credentials, particularly undergraduate grade point average (GPA) and standardized examinations such as the Physics Graduate Record Examination (GRE). These measures are commonly treated as indicators of scientific potential and used to screen applicants, despite uncertainty about their ability to predict subsequent research success.

Reliance on a small number of metrics, such as GPA or GRE scores, can also introduce systematic biases into selection. For instance, a study of six selective Physics PhD programs in the US, found that undergraduate GPA and GRE scores strongly influenced applicants’ progression through shortlisting and admission, contributing to disparities affecting groups historically underrepresented in physics \citep{Posselt2019}. 
Their ability to predict later outcomes is considerably less clear, undergraduate GPA shows only modest associations with graduate marks and PhD completion, while most GRE components have limited predictive value and substantial demographic differences \citep{Miller2019,Verostek2021}. Moreover, neither undergraduate GPA nor GRE scores consistently predict subsequent publication output \citep{Hall2017,MonetaKoehler2017}. Among astronomy prize postdoctoral fellows, Physics GRE scores were likewise unrelated to first-author publication productivity \citep{Levesque2015}.



Similar quantitative benchmarks continue to dominate subsequent career stages. While undergraduate marks largely determine eligibility for PhD funding, doctoral researchers are later evaluated through publication-based metrics, such as the number of peer-reviewed articles produced during their PhD. These measures persist throughout the academic pipeline, where publication records strongly influence access to postdoctoral positions, competitive fellowships, and permanent academic appointments. Hence, reinforcing a system in which numerical indicators are repeatedly used as proxies for scientific potential and future success.
The transition from marks-based selection to publication-based evaluation raises a fundamental question: whether the metric used to allocate early research opportunities is meaningfully associated with the outcomes valued later in the academic career.

Together, these practices reinforce an evaluation model in which early academic marks  are treated as predictors of long-term scientific success, despite limited empirical evidence supporting their validity. This raises important questions about the fairness and effectiveness of current selection mechanisms, particularly at the earliest career stages where opportunities are most strongly constrained.

A second relevant career outcome is attainment of a prestigious fellowship. In Spain, the Ramón y Cajal (RyC) fellowship is one of the most competitive national programs for research-career consolidation. RyC candidates are evaluated primarily on their research record, independence, international mobility, and  leadership, with no consideration given to undergraduate marks. RyC attainment therefore provides an indicator of later competitive career recognition, and therefore offers a complementary outcome with which to examine whether early academic marks remain associated with subsequent career progression.

In this context, this work uses secondary data from an anonymous survey of the Spanish astronomical community  distributed through the Spanish Astronomical Society (Sociedad Española de Astronomía, SEA) in 2024 \citep{LaraLopez2026}, complemented by anonymized undergraduate marks records from the Complutense University of Madrid (Universidad Complutense de Madrid, UCM).


This study addresses two questions. First, whether the distributions of undergraduate marks across the Bachelor of Science in Physics (BSc in Physics) and PhD samples exhibit different patterns for women and men, consistent with gender-dependent selection during progression into doctoral research. Second, whether undergraduate marks are associated with subsequent scientific achievement, assessed through publication output and attainment of a Ramón y Cajal  fellowship.

\section{Methods}\label{Methods}

\subsection{Data}\label{Data}

This study constitutes a secondary analysis of two pre-existing datasets. The first dataset comprises responses to a voluntary online survey conducted in 2024 by the Women and Astronomy Commission of the SEA. Participation was restricted to adult professional members of the Spanish astronomical community who held a PhD. Before beginning the survey, prospective respondents were informed of its purpose, the information requested, and the intention to publish statistical analyzes of the results.
The survey was fully anonymous: no names, email addresses, institutional affiliations, or other direct personal identifiers were collected. 
{At the time of the survey, the SEA had 655 members who held a PhD, of whom 32.8\% identified as women, 66.4\% as men, and 0.8\%  as non-binary or preferred not to disclose their gender. The survey received 218 responses, corresponding to  one-third (33.3\%) of this population. Of these respondents, 190 reported their final undergraduate mark: 74 (39.0\%) identified as women, 111 (58.4\%) as men, and 5 (2.6\%) as non-binary. The gender distribution of the survey sample was therefore broadly comparable to that of the eligible SEA members, although women and non-binary respondents were  slightly overrepresented.} Given the small size of the non-binary subgroup, it was not included in the gender-stratified statistical analyzes.


The variables used in the present study were gender, attainment of a Ramón y Cajal fellowship, final undergraduate mark, year of PhD completion, and the numbers of first-author and total peer-reviewed publications produced by the end of the PhD, and accumulated by the time of the survey. A copy of the complete survey questionnaire is available in the Supplementary Material.

Because the survey sample comprises only individuals who progressed into professional astronomy after completing a PhD, an undergraduate reference sample was required to examine differences associated with progression into doctoral research. De-identified records were therefore obtained for the 2023 and 2024 cohorts of Physics graduates from the  UCM. The dataset was provided with written authorization from the Dean’s Office of the Faculty of Physical Sciences and contained only final undergraduate marks and gender. The researcher received no names or other direct identifiers. All marks were expressed on a 0--100 scale, with 50 representing the passing threshold.

First,  a Bayesian Region of Practical Equivalence  \citep[ROPE,][]{Kruschke2018} test was performed to assess whether any meaningful differences existed between the two groups within each gender. The results confirmed that differences between the 2023 and 2024 groups for the same gender (e.g. women in 2023 versus women in 2024) were negligible. Therefore, the data from both generations were combined for subsequent analyzes. The final sample includes information for 479 students: 137 women (28.6\%) and 342 men (71.4\%).

\begin{figure}[!t]
\centering
\includegraphics[width=\columnwidth]{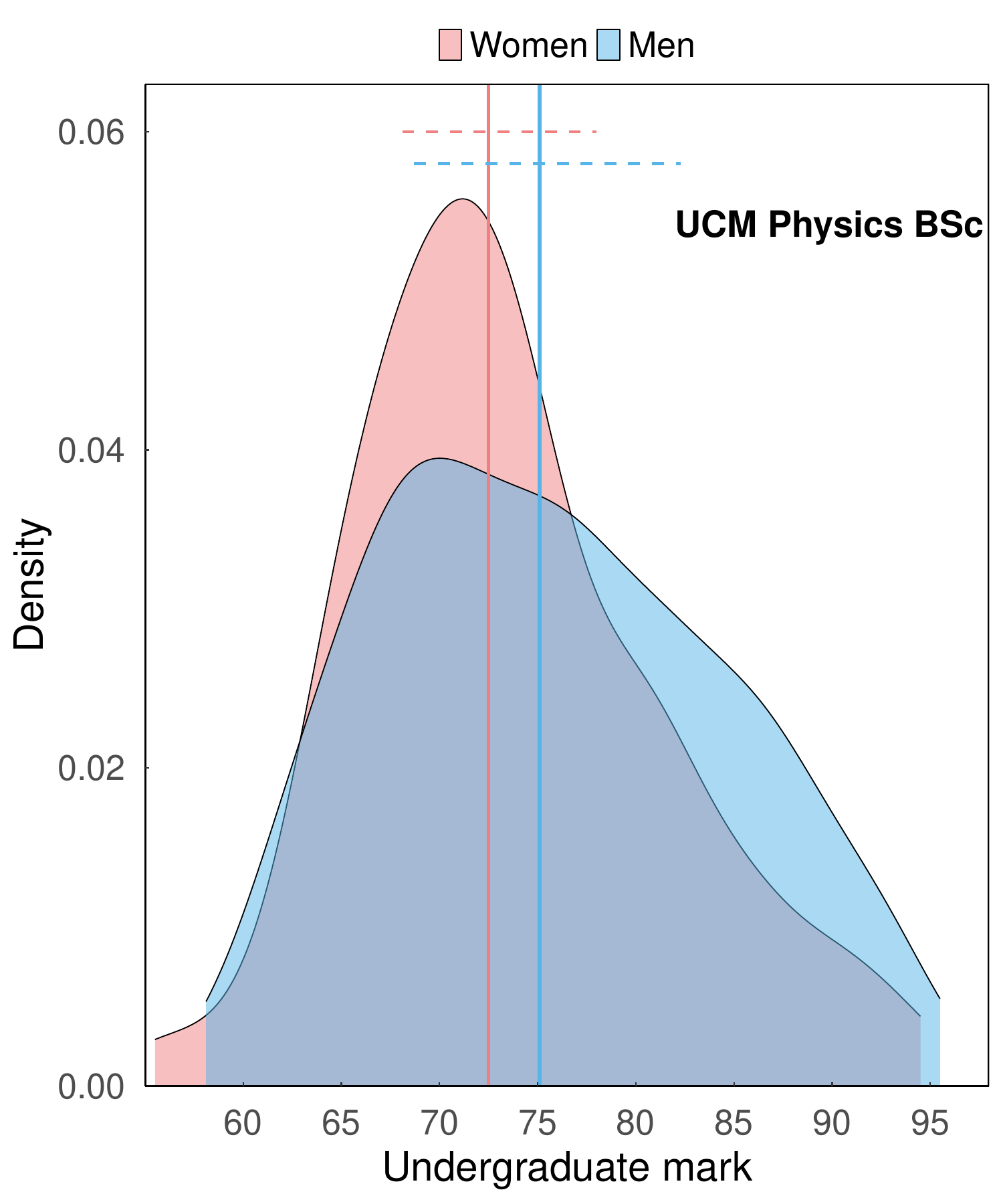}
\caption{Density distributions of undergraduate marks for women and men Physics students at UCM. Vertical solid lines indicate the median of each distribution, and horizontal dashed lines represent the 25th–75th percentile range for each gender.}\label{HistUCM}
\end{figure}

The distribution of final BSc marks for Physics graduates at UCM is shown in Fig. \ref{HistUCM}, with summary statistics reported in Table \ref{StatsUndergrad}, separated by gender. 
Although men scored  2.6 points higher in the median and 2.2 points higher in the mean than women, the standard deviations were 7.8 for women and 8.8 for men, indicating greater variability among male students. A formal assessment of the practical significance of this difference is presented later.

Once the  baseline had been established, the final undergraduate marks of professional astronomers with PhDs were analyzed. In the survey, participants were asked to report their final undergraduate mark. Given the variety of institutions represented, potential differences among universities, including variations in educational plans and curricula, were not considered at this stage.

\begin{figure*}[!t]
\centering
\includegraphics[width=0.49\textwidth]{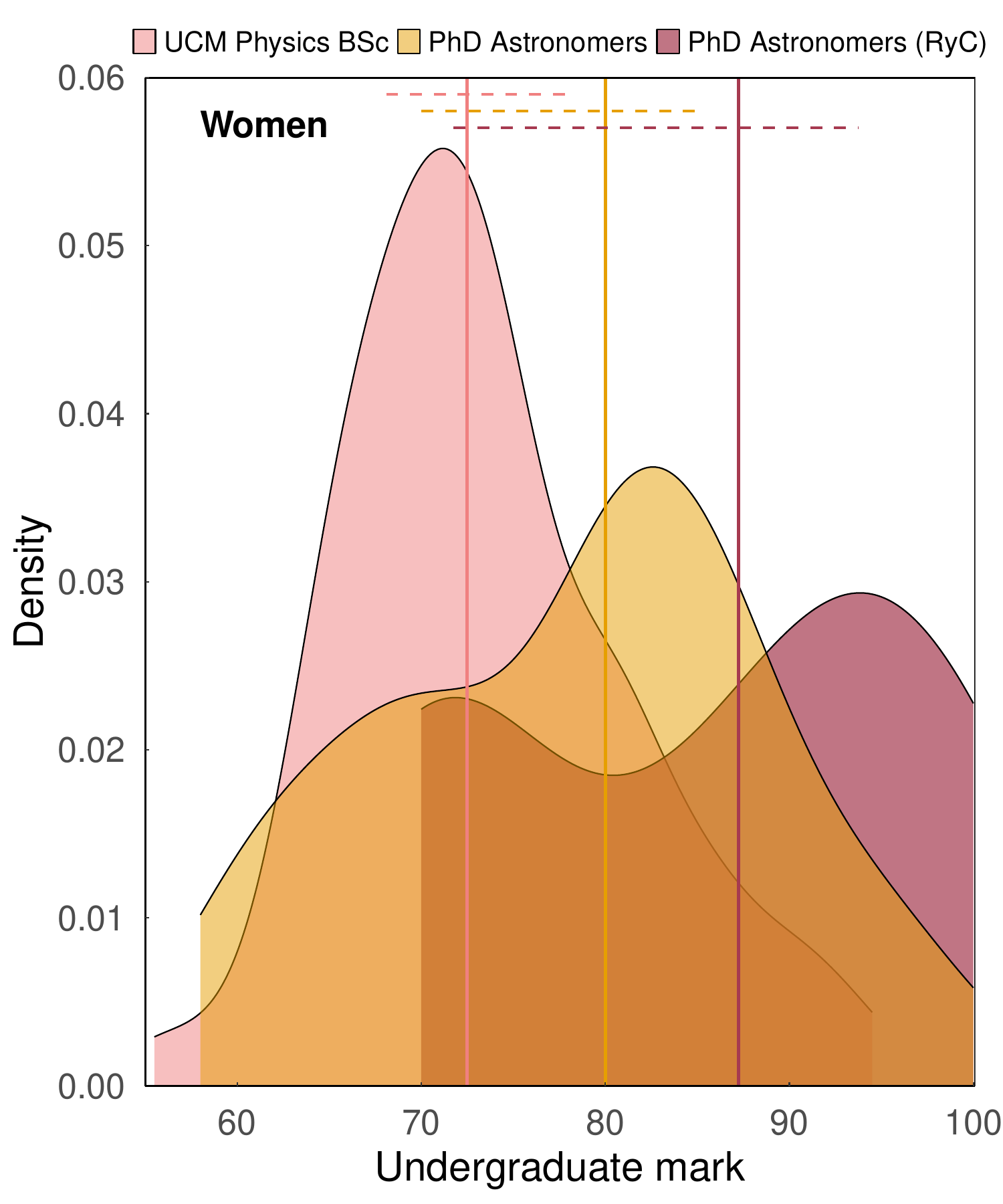}
\includegraphics[width=0.49\textwidth]{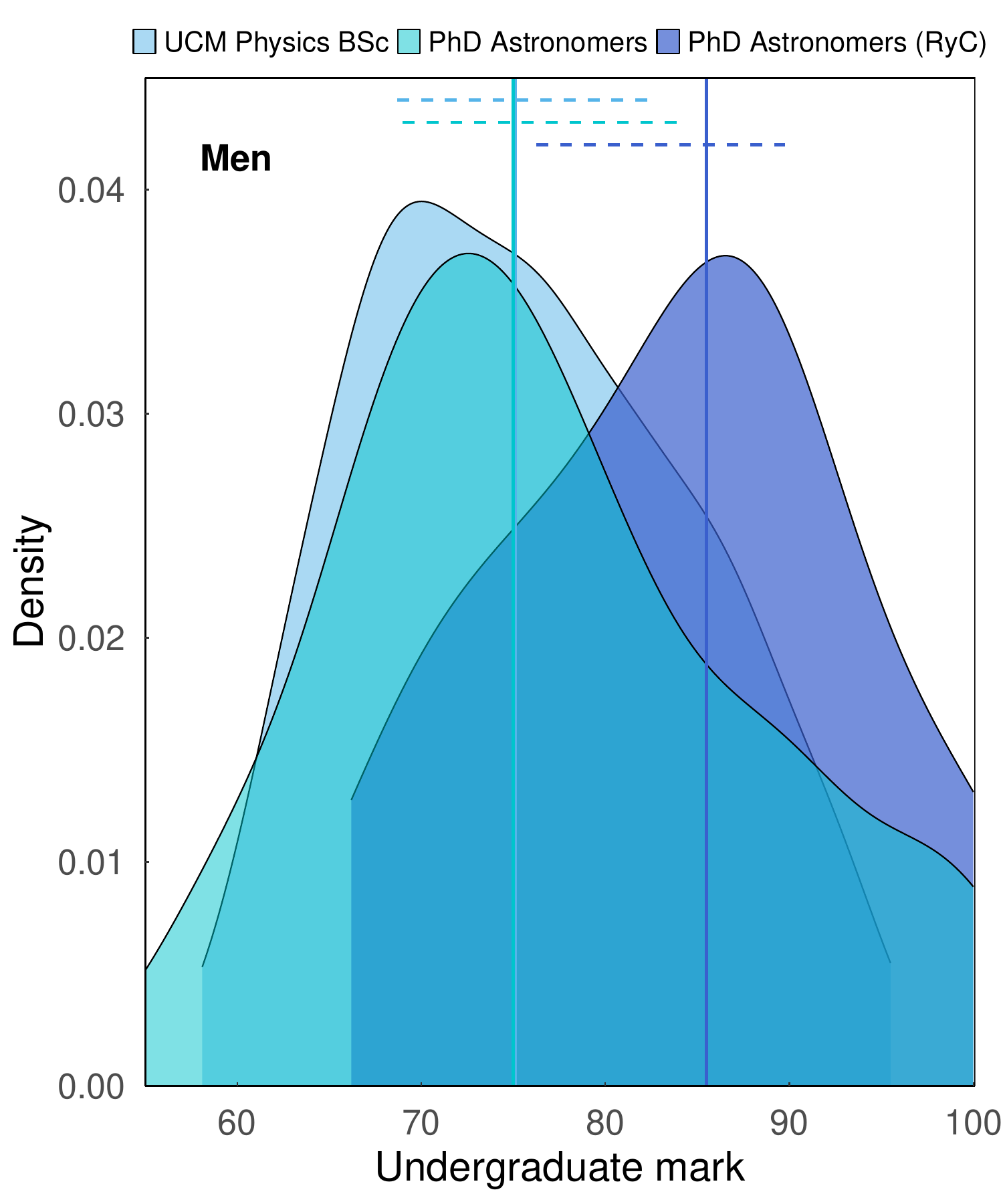}
\caption{Distribution of undergraduate marks for women and men. The colored distributions (as indicated in the legend) represent final undergraduate marks for UCM Physics undergraduates, PhD-holding astronomers from the SEA, and RyC fellows. Vertical solid lines indicate the median of each distribution, and horizontal dashed lines represent the interquartile range (IQR; 25th–75th percentiles).}\label{UCMvsSEA}
\end{figure*}

Figure \ref{UCMvsSEA} presents the distribution of undergraduate marks by gender for three groups: UCM Physics students, PhD astronomers who have obtained a RyC fellowship, and PhD astronomers (excluding RyC fellows).  The mean and median marks, standard deviations, and interquartile ranges, separated by gender, are summarized in Table \ref{StatsUndergrad}. The median values for women are  80.0, and 87.3 for PhD astronomers, and RyC fellows, respectively. For men, the corresponding medians are 75.0, and 85.5.

Interestingly, the median undergraduate grade remains unchanged between male UCM Physics BSc, and male PhD astronomers, whereas for women, it increases by 7.5 points. This result suggests a gender-dependent pattern in progression to PhD programs and research careers in astronomy, disproportionately affecting women.

%
%

\begin{table*}[!t]
\centering
\footnotesize
\setlength{\tabcolsep}{3.5pt}
\caption{Summary statistics of undergraduate marks for UCM Physics graduates, PhD astronomers (excluding RyC fellows), and RyC fellows, separated by gender. For each group, the table reports the sample size (N), median and mean, standard deviation (SD), and interquartile range (IQR; 25th--75th percentiles).}
\label{StatsUndergrad}

\begin{tabular}{l r c r c r c r c}
\toprule
\multirow{2}{*}{Group}
& \multicolumn{4}{c}{\textbf{Women}}
& \multicolumn{4}{c}{\textbf{Men}} \\
\cmidrule(lr){2-5}\cmidrule(lr){6-9}
& N & Median $\mid$ Mean & SD & IQR
& N & Median $\mid$ Mean & SD & IQR \\
\midrule
UCM Physics BSc
& 137 & $72.5 \mid 73.5$ & 7.8 & 68.1--78.0
& 342 & $75.1 \mid 75.7$ & 8.8 & 68.7--82.3 \\

PhD astronomers 
& 60 & $80.0 \mid 78.3$ & 10.6 & 70.0--85.0
& 93 & $75.0 \mid 76.6$ & 11.3 & 69.0--84.0 \\

RyC fellows
& 14 & $87.3 \mid 85.1$ & 11.9 & 71.8--93.8
& 18 & $85.5 \mid 83.7$ & 9.8 & 76.3--89.8 \\
\bottomrule
\end{tabular}
\end{table*}

 \subsection{Statistical analysis}\label{StatisticalAnalysis}


\subsubsection{Bayesian comparison of undergraduate marks}\label{BayesComparison}

Bayesian bootstrap analyzes \citep{Rubin1981} were used to perform all pairwise comparisons of undergraduate marks among the UCM Physics BSc, PhD astronomer, and Ramón y Cajal cohorts, separately for women and men. Women and men were also compared directly within each cohort. Gender differences in progression across career stages were additionally assessed by comparing the corresponding changes in marks between women and men.

For each comparison, 100,000 bootstrap draws were generated by assigning random weights from a symmetric Dirichlet distribution to the observations in each group. The weighted group means and their difference were calculated for every draw, producing a posterior distribution of the mean difference. Positive values indicate higher marks in the first group named in the comparison, whereas negative values favor the second group. Each difference was summarized by its posterior mean and 95\% highest-density interval (HDI). An HDI that excludes zero indicates that the posterior distribution supports a consistent direction of the difference, whereas an HDI that includes zero remains compatible with differences in either direction.
This non-parametric approach does not require the data to follow a normal distribution or any other predefined distributional form, making it well suited to the distributions observed in the sample.

To assess practical as well as statistical relevance, a region of practical equivalence (ROPE) was defined as $\pm0.2$ standard deviations \citep{Kruschke2018}. For comparisons across career stages within the same gender, the corresponding BSc standard deviation was used as the reference. For comparisons between women and men within a cohort, the standard deviation of the combined sample was used. The posterior probability $P(\Delta\in\mathrm{ROPE})$  quantifies the probability that  the difference falls within the ROPE and is therefore too small to be considered substantively meaningful (region of practical equivalence).  Higher values therefore indicate greater support for practical equivalence. 
Conversely, an HDI lying entirely outside the ROPE indicates a practically meaningful difference.

Finally, the probability of superiority (PS) was estimated as the probability that a randomly selected individual from the first group would have a higher undergraduate mark than a randomly selected individual from the second group. A value of $\mathrm{PS}=0.5$ indicates no tendency for either group to have higher marks, whereas values increasingly above or below 0.5 indicate greater separation in favor of the first or second group, respectively.

All Bayesian bootstrap calculations were implemented in R using  custom code. Dirichlet weights and posterior mean differences were generated directly in R, while the 95\% highest-density intervals were calculated using the \texttt{hdi} function from the \texttt{bayestestR} package \citep{Makowski2019}. Probabilities of practical equivalence and superiority were calculated directly from the resulting posterior draws.

\subsubsection{Bayesian correlation analysis}\label{BayesCorrelation}

To quantify the association between undergraduate marks and publication output,   two-sided Bayesian Pearson correlation tests were performed with 10,000 simulations  using the \texttt{correlationBF} function from the \texttt{BayesFactor} package in R \citep{MoreyRouder2024}. The primary analysis considered the number of first-author peer-reviewed publications produced by the end of the PhD and was conducted for both the full sample and the Ramón y Cajal subgroup. The analyzes were subsequently repeated using first-author publications accumulated by the time of the survey and the total number of peer-reviewed publications. 

The test evaluates the evidence for a linear correlation relative to the absence of correlation, using the default prior implemented in \texttt{correlationBF} \citep{Jeffreys1961,Ly2016}. Evidence was quantified using the Bayes factor (BF), with values above one favoring a correlation and values below one favoring the absence of a correlation. Values  of $\mathrm{BF} \geq 3$ and $\mathrm{BF} \geq 10$ were interpreted as moderate and strong evidence for a correlation, respectively \citep{KassRaftery1995}. Because publication output accumulates throughout a research career, analyzes based on publications at the time of the survey were also repeated within restricted ranges of years since PhD to assess the influence of career length.


\section{Results}\label{Results}

\subsection{Undergraduate mark differences across gender and career stages}\label{Undergradandgender}

\begin{figure*}[!t]
\centering
\includegraphics[width=0.96\textwidth]{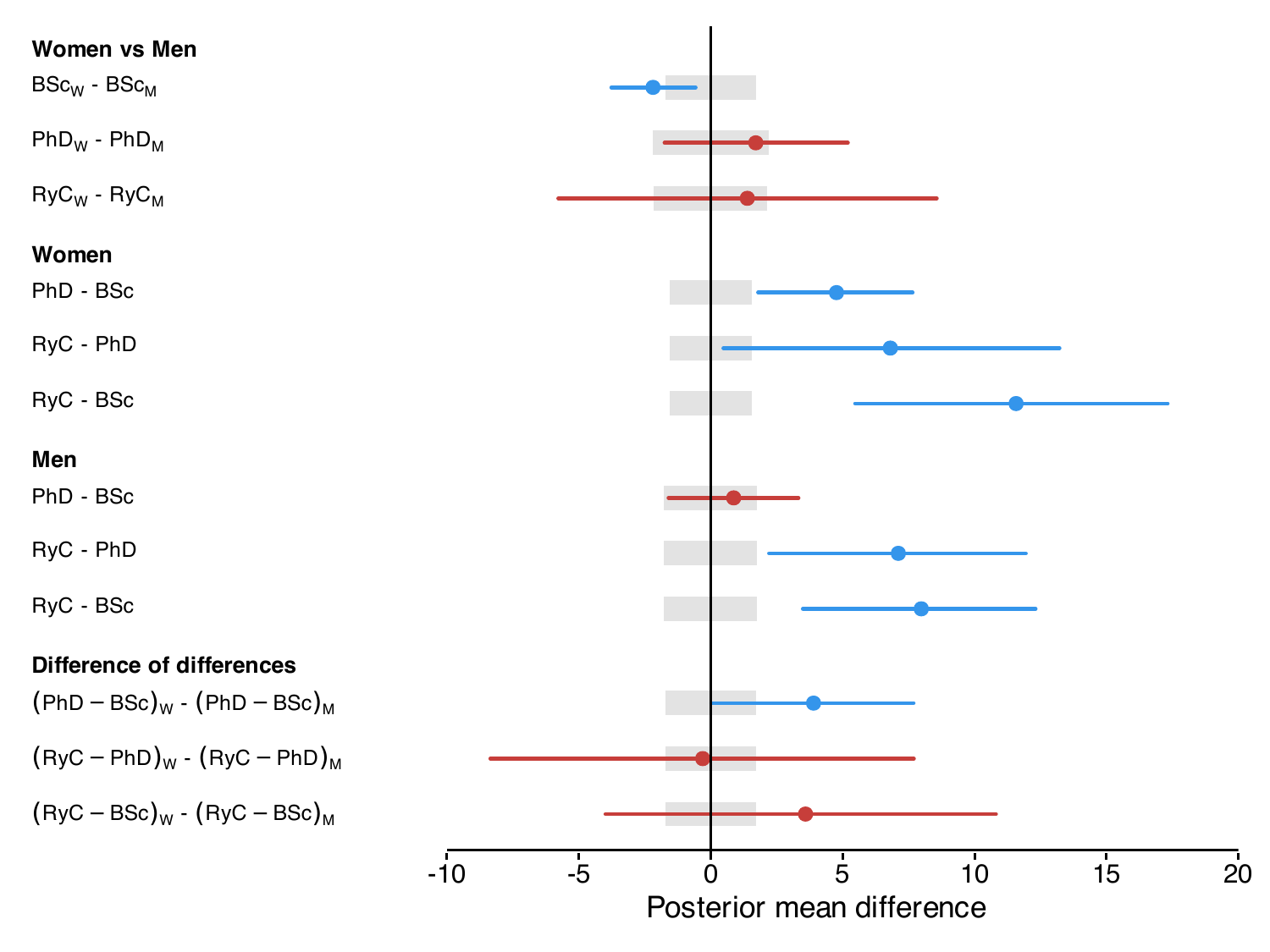}
\caption{Posterior mean differences in undergraduate marks for different cohorts, women and men, within-gender cohort comparisons, and differences of differences between genders. Points represent the posterior mean estimates, while the horizontal lines indicate the corresponding 95\% highest-density intervals (HDIs). Light-gray bands show the  regions of practical equivalence (ROPE). Blue intervals exclude zero, whereas red intervals include zero, indicating that the data remain compatible with no difference. Positive values indicate higher marks for the first group in each comparison.}\label{BayesianPosterior}
\end{figure*}

The analysis included four sets of comparisons: women and men were compared within each academic cohort; career stages were compared pairwise among women and among men separately; and gender differences in the changes across career stages were assessed through differences of differences. A Bayesian bootstrap analysis was performed for each pairwise comparison. The complete set of comparisons is listed in the first column of Table~\ref{tab:bayesian_bootstrap_comparisons} and along the vertical axis of Fig.~\ref{BayesianPosterior}.

Among women, the Bayesian bootstrap analyzes revealed a progressive increase in undergraduate marks across career stages (Table~\ref{tab:bayesian_bootstrap_comparisons} and Fig.~\ref{BayesianPosterior}, Women section), with RyC researchers showing the highest marks, followed by PhD astronomers and the BSc Physics reference sample: RyC $>$ PhD astronomers $>$ BSc. All three pairwise comparisons had 95\% highest-density intervals (HDIs) that excluded zero and low posterior probabilities of practical equivalence ($P(\Delta \in \mathrm{ROPE}) \leq 0.052$), providing evidence that the observed differences were meaningful. However, comparisons involving the  RyC sample had substantially wider HDIs, reflecting greater uncertainty in the estimated differences.

Among men, RyC researchers also exhibited higher undergraduate marks than both PhD astronomers and the general BSc population (Table~\ref{tab:bayesian_bootstrap_comparisons}, and Fig.~\ref{BayesianPosterior}, Men section). Both comparisons showed 95\% HDIs excluding zero and low posterior probabilities of practical equivalence ($P(\Delta \in \mathrm{ROPE}) \leq 0.016$), indicating meaningful differences, although the wider HDIs for comparisons involving the  RyC sample reflected greater uncertainty in the estimated effects.
 On the other hand, no meaningful difference was found between PhD astronomers and BSc Physics graduates. The 95\% HDI spanned zero ([-1.60, 3.33]), nearly three-quarters of the posterior distribution lay within the ROPE ($P(\Delta \in \mathrm{ROPE}) = 0.749$), and the probability of superiority was close to chance (PS = 0.515). These results indicate a pattern of RyC $>$ PhD astronomers $\approx$ BSc among men.

Direct comparisons between women and men within each academic stage showed a different pattern (Table~\ref{tab:bayesian_bootstrap_comparisons}, women vs men section). 
Among the  BSc Physics population, men had undergraduate marks that were, on average, 2.19  points higher than those of women. Although the 95\% HDI excluded zero, 27.7\% of the posterior distribution fell within the ROPE, and a PS = 0.430, indicating that the difference, while credible, is modest in practical terms.  
In contrast, no meaningful gender differences in undergraduate marks were found among PhD astronomers or RyC researchers.

The results suggest that the transition from the BSc population to the PhD stage differs by gender. Among men, undergraduate marks remained essentially unchanged between the BSc and PhD cohorts, whereas among women they increased by 4.77  points. This pattern is particularly striking because the general BSc population shows the opposite trend, with men achieving slightly higher undergraduate marks than women by 2.19 points.

To formally assess whether the BSc-to-PhD increase in undergraduate marks differed by gender, the posterior distributions of the BSc--PhD mean differences were compared between women and men, i.e. \((\mathrm{PhD}-\mathrm{BSc})_{\rm W} - (\mathrm{PhD}-\mathrm{BSc})_{\rm M}\) (last section of Table~\ref{tab:bayesian_bootstrap_comparisons}  and Fig.~\ref{BayesianPosterior}). 
This comparison yielded a mean difference of 3.90  points, with only a 12.8\% posterior probability of practical equivalence. Notably, this difference exceeded the initial 2.19 points gender difference observed in the BSc population, leading to a reversal of the gender difference in the PhD cohort.
By contrast, analogous comparisons for the transitions from PhD-to-RyC and from the BSc-to-RyC cohorts showed no evidence of gender-dependent differences. 

Thus, the gender-dependent pattern appears to be specific to the transition into doctoral training rather than to subsequent stages of the academic career. Possible explanations for this pattern are discussed in Sect.~\ref{Discussion}.

\begin{table*}[!t]
\centering
\caption{Bayesian bootstrap comparisons of undergraduate marks across UCM Physics BSc (BSc), PhD astronomers (PhD), and RyC researchers. Results are shown for comparisons between women and men within each academic stage, comparisons among academic stages within each gender, and the difference between posterior mean differences between women and men. The columns report the posterior mean difference with its 95\% highest density interval (HDI), the posterior probability that the mean difference exceeds or falls within the region of practical equivalence (ROPE), and the probability of superiority (PS) with its 95\% HDI.}
\label{tab:bayesian_bootstrap_comparisons}

{\footnotesize
\setlength{\tabcolsep}{3pt}

\begin{tabular}{l@{\hspace{2pt}}cccc}
\toprule
Comparison
& \shortstack{Mean difference \\ {[95\% HDI]}}
& $P(\Delta\in\mathrm{ROPE})$
& \shortstack{PS \\ {[95\% HDI]}} \\
\midrule

\multicolumn{4}{c}{\textbf{Women vs Men}} \\

BSc$_{\rm W}$ -- BSc$_{\rm M}$
& $-2.19$ [$-3.76$, $-0.57$]
& 0.277
& 0.430 [0.377, 0.485] \\

PhD$_{\rm W}$ -- PhD$_{\rm M}$
& 1.71 [$-1.75$, 5.20]
& 0.595
& 0.552 [0.460, 0.646] \\

RyC$_{\rm W}$ -- RyC$_{\rm M}$
& 1.39 [$-5.78$, 8.57]
& 0.409
& 0.539 [0.332, 0.743] \\

\midrule
\midrule
\multicolumn{4}{c}{\textbf{Women}} \\

PhD -- BSc
& 4.77 [1.80, 7.65]
& 0.016
& 0.640 [0.549, 0.732] \\

RyC -- PhD 
& 6.81 [0.48, 13.22]
& 0.052
& 0.667 [0.500, 0.826] \\

RyC -- BSc
& 11.58 [5.47, 17.32]
& $<0.001$
& 0.768 [0.623, 0.903] \\

\midrule
\midrule
\multicolumn{4}{c}{\textbf{Men}} \\

PhD  -- BSc
& 0.87 [$-1.60$, 3.33]
& 0.749
& 0.515 [0.444, 0.583] \\

RyC -- PhD
& 7.11 [2.21, 11.94]
& 0.016
& 0.685 [0.561, 0.800] \\

RyC -- BSc
& 7.98 [3.49, 12.31]
& 0.003
& 0.724 [0.605, 0.839] \\

\midrule
\midrule
\multicolumn{4}{c}{\textbf{Difference of differences}} \\

$(\mathrm{PhD}-\mathrm{BSc})_{\rm W}
-(\mathrm{PhD}-\mathrm{BSc})_{\rm M}$
& 3.90 [0.02, 7.69]
& 0.128
& -- \\

$(\mathrm{RyC}-\mathrm{PhD})_{\rm W}
-(\mathrm{RyC}-\mathrm{PhD})_{\rm M}$
& -0.30 [-8.35, 7.70]
& 0.322
& -- \\

$(\mathrm{RyC}-\mathrm{BSc})_{\rm W}
-(\mathrm{RyC}-\mathrm{BSc})_{\rm M}$
& 3.59 [-3.99, 10.81]
& 0.225
& -- \\

\bottomrule
\end{tabular}
}

\end{table*}



\subsection{Relationship between undergraduate marks and peer-reviewed publications}\label{UndergradvsPublications}
   


As a second indicator of scientific success and productivity,  the number of peer-reviewed publications was examined. Astronomers were asked to report how many peer-reviewed publications they had published as first author and in total, both by the end of their PhD and at the time of the survey. 
Publication rates vary substantially across astrophysical subfields, particularly in large surveys and collaborations, where publication counts tend to be higher. However, given the broad disciplinary diversity represented within the SEA, subfield-dependent differences were not accounted for at this stage of the analysis. Instead, the analysis focuses on first-author peer-reviewed publications.

\begin{figure*}[!t]
\centering
\includegraphics[width=0.72\textwidth]{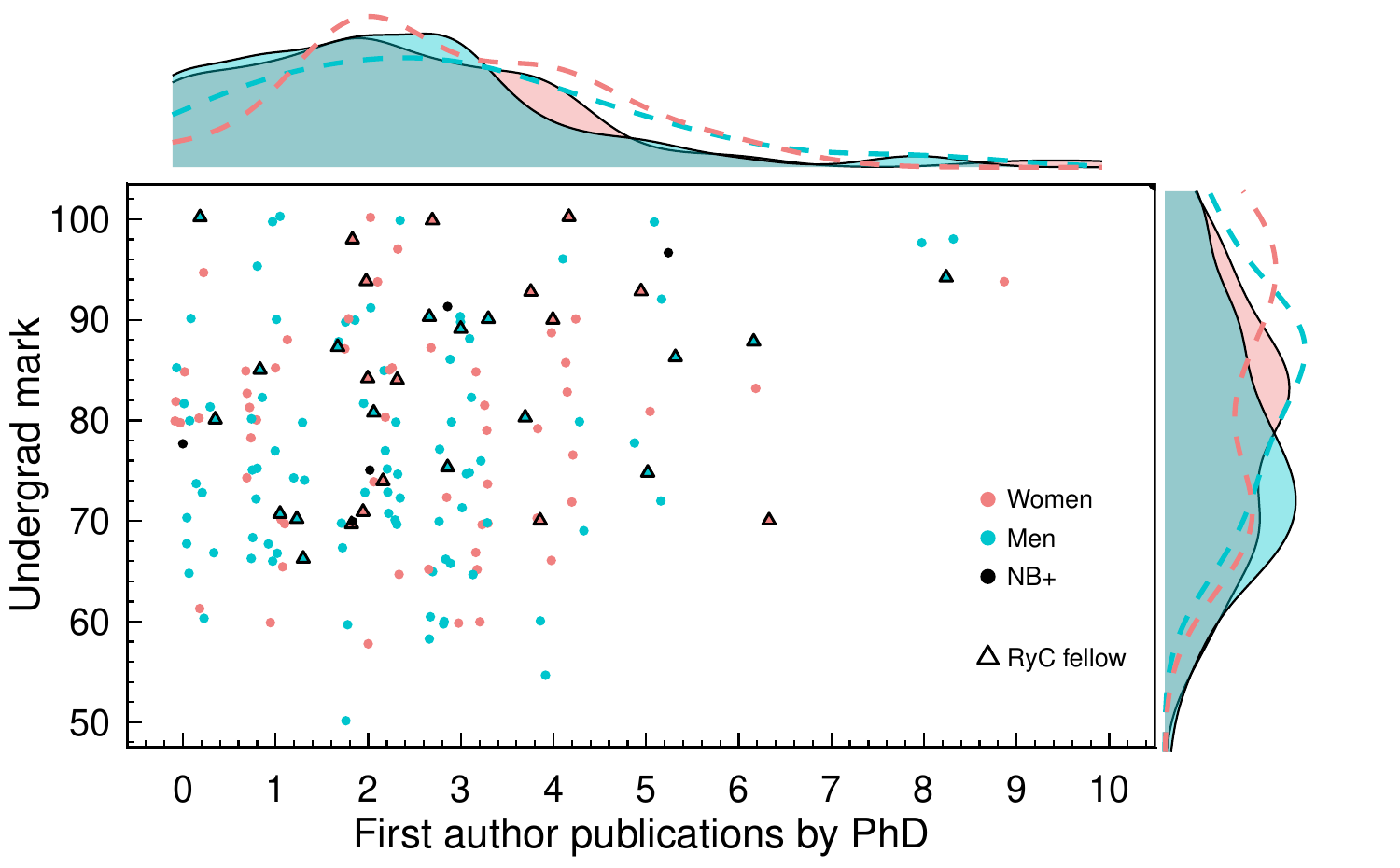}
\caption{First-author publications by the end of the PhD versus undergraduate marks for SEA members. Data points are color-coded by gender, as indicated in the legend, with triangles denoting RyC fellows. A jitter function was applied to both axes to reduce overlap between data points. The top and right marginal panels show the distributions of first-author publications and undergraduate marks, respectively, with dashed curves indicating the RyC group.}\label{FirstAuthorByPhDVsMarks}
\end{figure*}

\begin{figure*}[!t]
\centering
\includegraphics[width=0.72\textwidth]{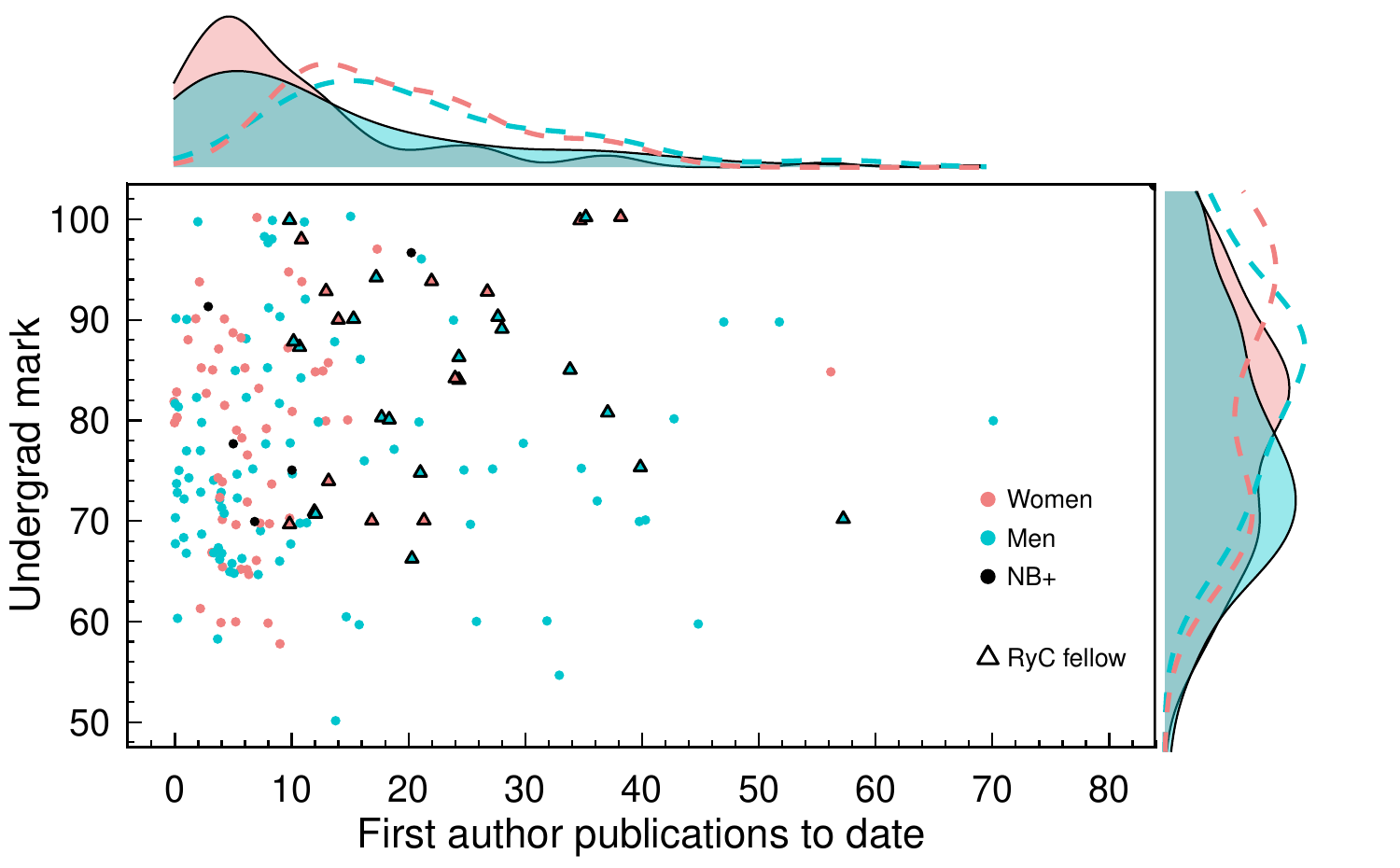}
\caption{First-author publications at the time of the survey versus undergraduate marks for SEA members. Colors and symbols follow the same notation as in Fig.~\ref{FirstAuthorByPhDVsMarks}.}\label{FirstAuthorTotalVsMarks}
\end{figure*}

The reported numbers of first-author publications are plotted against undergraduate marks in Figure~\ref{FirstAuthorByPhDVsMarks} (by the end of the PhD) and Figure~\ref{FirstAuthorTotalVsMarks} (at the time of the survey). For clarity, a jitter function was applied to both axes to slightly offset overlapping data points. Data points are color-coded by gender, with distinct marker shapes used to identify researchers who have been awarded a RyC fellowship. The top and right panels in both figures show the distributions of undergraduate marks (right) and  publications (top), with dashed lines highlighting the RyC subgroup.

The median number of first author publications by PhD for both women and men is 2, whereas for RyC fellows is 2 and 3, respectively.
On the other hand, the number of first author publications by the time of the survey is 6.5 and 10 for women and men, respectively, and 17 and 18 for RyC fellows, respectively.

In the analysis,  a Bayes factor of $\mathrm{BF} = 0.82$ was obtained for the full sample, and a $\mathrm{BF} = 0.57$ for the Ramón y Cajal group. Both values are below unity, indicating that the data do not support a correlation between undergraduate marks and publications.


The distribution of years since PhD among the sample is broad, with a median of 13 years. Time since PhD is therefore an important variable to consider, as researchers with longer careers are naturally more likely to accumulate a higher number of first-author publications. To account for this effect, I repeated the analysis by restricting the sample to narrower ranges of years since PhD (e.g. 2--6 years, 8--13 years). Across all tested ranges, the resulting Bayes factors remain consistently below 1, indicating no evidence for a correlation between undergraduate marks and publication output even when controlling for career length. When considering the total number of peer-reviewed publications (instead of first-author), the results remain unchanged.

Data from Figure \ref{FirstAuthorTotalVsMarks}  indicate that RyC fellows generally have a higher number of first-author publications than their peers, typically exceeding 10 publications, and also tend to have higher undergraduate marks than the broader population of astronomers, as indicated in the previous section. 
However, within the RyC group itself, no correlation is observed between the number of publications and undergraduate marks. Moreover, undergraduate marks among RyC fellows span a wide range, from approximately 65 to 100, indicating that successful research careers can emerge from across the full spectrum of academic performance.


 { 
\section{Discussion}\label{Discussion}

The results suggest a gender-differentiated pattern in progression towards PhD programs in astronomy. 
Among women, undergraduate marks increased between the BSc reference sample and the PhD population by 4.77 points, whereas no comparable shift was observed among men (Table~\ref{tab:bayesian_bootstrap_comparisons}). 
Although the separation between the female BSc and PhD distributions was moderate, the estimated mean difference was relatively precise: its 95\% HDI was narrow and lay entirely outside the ROPE.  By directly comparing the BSc-to-PhD differences estimated separately within each gender, the difference-of-differences analysis showed that the increase remained larger for women after accounting for the corresponding change among men.

However, the available data cannot identify the stage or mechanism through which this pattern emerged. In this discussion, selection is therefore understood in a broad demographic sense, encompassing both institutional selection and individuals’ decisions to enter, continue in, or leave the academic pipeline.  Several non-exclusive explanations are considered in the next subsections.

\subsection{Gender-differentiated progression into doctoral research}\label{GenderedProgression}

\textit{(i) Role models and belonging}:  The limited presence of women in senior and tenured positions reduces both, the availability of women role models and access to women mentors, which has been shown to affect the sense of belonging and career persistence, particularly at postgraduate and postdoctoral stages \citep{Dennehy2017}. 
This is consistent with the Stereotype Inoculation Model \citep{Dasgupta2011}, which suggests  that exposure to same-group experts and peers acts as a “social vaccine” against negative stereotypes, buffering self-doubt and promoting persistence, especially during critical developmental transitions.

\textit{(ii) Self-selection and risk tolerance under uncertainty:} Gender differences in responses to risk and uncertainty may also contribute to the observed pattern. Studies report average gender differences in risk-taking and entry into competition \citep{Byrnes1999,Croson2009,Niederle2007}, although their magnitude depends strongly on context and measurement \citep{Filippin2016}. Uncertainty surrounding doctoral funding, together with viable career paths outside academia, may therefore influence decisions about applying for or beginning a PhD \citep{OECD2023}. This interpretation is consistent with informal observations by UCM faculty who have taught several generations of Master's students: male students may be more likely to pursue a PhD under conditions of greater precarity, such as starting doctoral studies without secured funding, whereas women may be less inclined to do so in the absence of clear institutional support. Although anecdotal, these observations are consistent with evidence that, in STEM fields where women are underrepresented, financial and family considerations play a particularly important role in women's decisions about whether to apply to graduate school \citep{Xu2016}.

Importantly, a generally lower propensity among women to pursue a PhD could explain their underrepresentation, but would not by itself explain the higher undergraduate marks observed among women who progressed. 
For self-selection to produce the observed distribution, it would need to be mark-dependent: women with intermediate or lower marks  might be more likely to opt out when the doctoral pathway is perceived as highly uncertain or competitive, whereas men with comparable marks might be more willing to proceed under the same conditions.
Such self-selection could produce the observed pattern without a differential formal admission threshold, but the present data cannot distinguish it from external evaluation or later attrition.



\textit{(iii) The Jennifer effect:} The findings could also be consistent with a growing body of literature documenting gender bias in assessments of scientific potential, often referred to as the “Jennifer effect”  \citep{MossRacusin2012}, whereby women are required to demonstrate higher levels of performance to be judged as equally competent or successful as their male counterparts. Experimental and observational studies across STEM fields have shown that women face systematically higher evaluation thresholds in hiring, funding, and mentoring decisions, despite equivalent records \citep{Wenneras1997, Lincoln2012,  LerchenmuellerSorenson2018, Witteman2019, Wijnen2021,   Hengel2022, ChinchillaRodriguez2025}.  
In this context, the increase in undergraduate marks observed between the female BSc reference sample and the female PhD population, together with the absence of a comparable shift among men, may reflect differential selection during progression into doctoral research.

Altogether, these mechanisms may result in higher selection thresholds for women early in their careers, filtering their participation in later, more advanced stages. Nevertheless, the present  data cannot determine whether the observed pattern arises from PhD admission practices, differential completion of doctoral training, subsequent retention in astronomy, self-selection, or a combination of these mechanisms.

As possible countermeasures, structured mentorship programs could be introduced at the Master's level, or earlier, to provide guidance, visible role models, and informed advice during a critical career transition. In astronomy, mentoring has been associated with whether researchers consider leaving the field, while the quality of doctoral advising has been linked to actual retention \citep{Ivie2016}.


In addition, measures intended to mitigate gender bias have already been implemented at some institutions. For example, the Space Telescope Science Institute (STScI) introduced dual-anonymous (double-blind) peer review for Hubble Space Telescope (HST) observing proposals in 2018, beginning with Cycle 26. Analyzes of proposal outcomes following this change show that previously reported gender differences in success rates were substantially reduced, with near parity between women and men. Notably, for the first time in nearly two decades, proposals led by women principal investigators achieved a slightly higher success rate (8.7\%) than those led by men (8.0\%) \citep{JohnsonKirk2020}. 
By analogy, implementing double-blind evaluation procedures in PhD scholarship allocations has the potential to help reduce unconscious bias and promote a fairer and more equitable assessment process.


\subsection{Undergraduate marks and subsequent research outcomes}\label{MarksVsPublications}

A second main finding is that undergraduate marks were not associated with subsequent research productivity, measured by the number of peer-reviewed publications. This absence of association was observed both in the full PhD sample and within the highly selected group of Ram\'on y Cajal fellows, indicating that undergraduate performance provides little information about later scientific output, even among the most successful researchers.

On the other hand, undergraduate marks showed only a modest association with attainment of a RyC fellowship. Women and men holding RyC fellowships had moderately higher marks than the overall astronomy PhD population, with probabilities of superiority of 66.7\% and 68.5\%, respectively. This increase was similar for both genders, providing no evidence of a gender-dependent pattern at this career stage. However, the distributions overlapped substantially, and marks among RyC fellows extended down to approximately 65, indicating that highly successful scientific careers can emerge across a wide range of undergraduate academic performance.

Taken together, the extensive overlap between groups and the absence of an association with publication output raise questions about the strong weight assigned to undergraduate marks in doctoral scholarship allocation. Success in basic research depends on a broader set of qualities, including problem-solving ability, creativity, research independence, leadership, and persistence, which are difficult to capture through undergraduate marks or standardized assessments \citep{MillerStassun2014}. Selection systems should therefore evaluate the predictive validity of marks and adopt transparent, predefined, and multidimensional criteria rather than allowing a single early-career metric to dominate consequential decisions.

}

\subsection{Limitations}\label{Limitations}

This study combines two independent datasets: records of undergraduate marks from recent Physics graduates at UCM and self-reported data from the SEA well-being survey. Comparisons between the UCM undergraduate cohort and SEA astronomers involve independent groups that differ in institutional context, academic generation, and data-collection method. These comparisons should therefore be interpreted as cross-sectional patterns.

{Survey participation was voluntary and corresponds to approximately one third of SEA members holding a PhD. Although this response rate limits the representativeness of the sample, its gender composition broadly reflected that of the eligible SEA members, reducing concerns about gender-related response bias.}

The UCM sample comprises two recent cohorts from a single Spanish university and may not fully represent the distribution of Physics marks across other institutions or earlier academic generations. Conversely, SEA respondents obtained their undergraduate degrees across a broad range of years, during which degree structures and grading practices changed, including the implementation of the Bologna framework. 

The study identifies a pattern consistent with gender-differentiated progression into doctoral research but cannot establish its underlying mechanism using the current data. In particular, the available data cannot distinguish among self-selection, differences in PhD scholarship or admission decisions, differential doctoral completion, subsequent retention in astronomy, or other unobserved factors. The results should therefore not be interpreted as direct causal evidence of discrimination by individual evaluators or selection committees.


Finally, these findings are specific to the Spanish astronomical community. Although consistent within this context, their applicability to other disciplines, where undergraduate marks may play a more central role in academic progression, remains to be tested.


\section{Final Remarks and Recommendations}\label{FinalRemarks}


\begin{itemize}

\item The data reveal a gender-dependent pattern consistent with a higher effective threshold for women progressing into doctoral research, whereas no comparable pattern was observed among men. The observed gender-dependent differences in progression to PhD programs support the broader adoption of double-blind assessment procedures in PhD evaluations. Evidence from major observing facilities, such as the STScI, has shown that anonymized proposal reviews lead to near gender parity in success rates. Applying similar principles to PhD admissions, by masking candidate identity where possible, could help mitigate unconscious bias and shift the focus toward the quality of the applicant rather than perceived “potential”.

\item The data indicate that undergraduate marks showed no evidence of predicting subsequent research productivity in terms of peer-reviewed publications, and only a modest association with attainment of a prestigious fellowship, with substantial overlap in their distributions. These results indicate that undergraduate marks are a poor predictor of long-term scientific success in astronomy, despite their heavy weight in PhD scholarship evaluations.

\item The limited predictive value of undergraduate marks supports re-evaluating the weight assigned to them in selection processes and exploring broader assessment criteria that may better capture future scientific potential. These may include, for example, early research experience, motivation, recommendation letters, and evidence of early scientific engagement, including peer-reviewed publications where available.

\item The gender-dependent pattern was most evident in the transition from the BSc to the PhD population, suggesting that interventions may be particularly valuable before doctoral training begins. Although mentorship was not examined  in this study, structured programs introduced during undergraduate or Master's studies could provide prospective researchers with guidance, visible role models, and clearer information about doctoral opportunities and funding. Such programs should be evaluated as a potential means of reducing self-selection and attrition among women before entry into doctoral research.
 

\end{itemize}

%
%
%
%
%
\section*{Acknowledgments}
The author gratefully acknowledges Prof. Fátima Martín Hernández,  Dean of the Faculty of Physics at the Complutense University of Madrid; Prof. Ángel Gómez Nicola, former Dean; and Prof. Armando Gil de Paz, Vice-Dean for Research, for their support in facilitating access to the undergraduate data used in this study.
The author acknowledges comments on an earlier draft from  B. Agís-González, N. Barrado-Izagirre, S. R. Berlanas, S. Bonoli, N. Ospina, I. Pintos Castro, I. Rebollido, M. Rodríguez-Baras, A. Rouco Escorial, and A. Vidal-García.

\section*{Funding}
MALL acknowledges grants PID2024-155875OB-I00 funded by \\
MICIU/AEI/\allowbreak10.13039/\allowbreak501100011033/\allowbreak FEDER, EU, and RYC2020-029354-I funded by MICIU/AEI/\allowbreak10.13039/\allowbreak501100011033, ``ESF Investing in your future'', and ``ESF+''.

\section*{Conflict of Interest Statement}
The author declares no competing interests.


\section*{Author contributions}
MALL conceived and designed the study, performed the data analysis, generated all figures, and wrote the manuscript.

\section*{Data availability}

The data used in this study are available from the corresponding author upon reasonable request.

\section*{Supplementary Material}

The Supplementary Material for this article can be found online at: \url{https://www.frontiersin.org/articles/10.3389/frma.2026.2017618/full\#supplementary-material}

\clearpage

\fontsize{8.3}{8.5}\selectfont


\begin{thebibliography}{36}
\providecommand{\natexlab}[1]{#1}
\expandafter\ifx\csname urlstyle\endcsname\relax
  \providecommand{\doi}[1]{doi:\discretionary{}{}{}#1}\else
  \providecommand{\doi}{doi:\discretionary{}{}{}\begingroup
  \urlstyle{rm}\Url}\fi
\providecommand{\selectlanguage}[1]{\relax}
\providecommand{\bibAnnoteFile}[1]{%
  \IfFileExists{#1}{\begin{quotation}\noindent\textsc{Key:} #1\\
  \textsc{Annotation:}\ \input{#1}\end{quotation}}{}}
\providecommand{\bibAnnote}[2]{%
  \begin{quotation}\noindent\textsc{Key:} #1\\
  \textsc{Annotation:}\ #2\end{quotation}}

\bibitem[{Byrnes et~al.(1999)Byrnes, Miller, and Schafer}]{Byrnes1999}
Byrnes, J.~P., Miller, D.~C., and Schafer, W.~D. (1999).
\newblock Gender differences in risk taking: A meta-analysis.
\newblock \emph{Psychol. Bull.} 125, 367--383.
\newblock \doi{10.1037/0033-2909.125.3.367}
\bibAnnoteFile{Byrnes1999}

\bibitem[{Chinchilla-Rodr{\'i}guez et~al.(2025)Chinchilla-Rodr{\'i}guez,
  Escabias, and Morillo}]{ChinchillaRodriguez2025}
Chinchilla-Rodr{\'i}guez, Z., Escabias, M., and Morillo, F. (2025).
\newblock Meeting evaluation criteria based on authorship positions by gender,
  academic age, and research field: the spanish case.
\newblock \emph{Res. Eval.} 34, rvaf008.
\newblock \doi{10.1093/reseval/rvaf008}
\bibAnnoteFile{ChinchillaRodriguez2025}

\bibitem[{Croson and Gneezy(2009)}]{Croson2009}
Croson, R. and Gneezy, U. (2009).
\newblock Gender differences in preferences.
\newblock \emph{J. Econ. Lit.} 47, 448--474.
\newblock \doi{10.1257/jel.47.2.448}
\bibAnnoteFile{Croson2009}

\bibitem[{Dasgupta(2011)}]{Dasgupta2011}
Dasgupta, N. (2011).
\newblock Ingroup experts and peers as social vaccines who inoculate the
  self-concept: the stereotype inoculation model.
\newblock \emph{Psychol. Inq.} 22, 231--246.
\newblock \doi{10.1080/1047840X.2011.607313}
\bibAnnoteFile{Dasgupta2011}

\bibitem[{Dennehy and Dasgupta(2017)}]{Dennehy2017}
Dennehy, T.~C. and Dasgupta, N. (2017).
\newblock Female peer mentors early in college increase women’s positive
  academic experiences and retention in engineering.
\newblock \emph{Proc. Natl Acad. Sci. USA} 114, 5964--5969.
\newblock \doi{10.1073/pnas.1613117114}
\bibAnnoteFile{Dennehy2017}

\bibitem[{Feldon et~al.(2024)Feldon, Litson, Cahoon, Feng, Walker, and
  Tofel-Grehl}]{Feldon2024}
Feldon, D.~F., Litson, K., Cahoon, B., Feng, Z., Walker, A., and Tofel-Grehl,
  C. (2024).
\newblock The predictive validity of the {GRE} across graduate outcomes: A
  meta-analysis of trends over time.
\newblock \emph{The Journal of Higher Education} 95, 120--148.
\newblock \doi{10.1080/00221546.2023.2187177}
\bibAnnoteFile{Feldon2024}

\bibitem[{Filippin and Crosetto(2016)}]{Filippin2016}
Filippin, A. and Crosetto, P. (2016).
\newblock A reconsideration of gender differences in risk attitudes.
\newblock \emph{Manag. Sci.} 62, 3138--3160.
\newblock \doi{10.1287/mnsc.2015.2294}
\bibAnnoteFile{Filippin2016}

\bibitem[{Hall et~al.(2017)Hall, O'Connell, and Cook}]{Hall2017}
Hall, J.~D., O'Connell, A.~B., and Cook, J.~G. (2017).
\newblock Predictors of student productivity in biomedical graduate school
  applications.
\newblock \emph{PLOS ONE} 12, e0169121.
\newblock \doi{10.1371/journal.pone.0169121}
\bibAnnoteFile{Hall2017}

\bibitem[{Hengel(2022)}]{Hengel2022}
Hengel, E. (2022).
\newblock Publishing while female: are women held to higher standards? evidence
  from peer review.
\newblock \emph{Econ. J.} 132, 2951--2991.
\newblock \doi{10.1093/ej/ueac032}
\bibAnnoteFile{Hengel2022}

\bibitem[{Ivie et~al.(2016)Ivie, White, and Chu}]{Ivie2016}
Ivie, R., White, S., and Chu, R.~Y. (2016).
\newblock Women's and men's career choices in astronomy and astrophysics.
\newblock \emph{Phys. Rev. Phys. Educ. Res.} 12, 020109.
\newblock \doi{10.1103/PhysRevPhysEducRes.12.020109}
\bibAnnoteFile{Ivie2016}

\bibitem[{Jeffreys(1961)}]{Jeffreys1961}
Jeffreys, H. (1961).
\newblock \emph{Theory of Probability} (Oxford: Oxford University Press), 3
  edn.
\bibAnnoteFile{Jeffreys1961}

\bibitem[{Johnson and Kirk(2020)}]{JohnsonKirk2020}
Johnson, S.~K. and Kirk, J.~F. (2020).
\newblock Dual-anonymization yields promising results for reducing gender bias:
  a naturalistic field experiment of applications for hubble space telescope
  time.
\newblock \emph{Publ. Astron. Soc. Pac.} 132, 034503.
\newblock \doi{10.1088/1538-3873/ab6ce0}
\bibAnnoteFile{JohnsonKirk2020}

\bibitem[{Kass and Raftery(1995)}]{KassRaftery1995}
Kass, R.~E. and Raftery, A.~E. (1995).
\newblock Bayes factors.
\newblock \emph{J. Am. Stat. Assoc.} 90, 773--795.
\newblock \doi{10.1080/01621459.1995.10476572}
\bibAnnoteFile{KassRaftery1995}

\bibitem[{Kruschke and Liddell(2018)}]{Kruschke2018}
Kruschke, J.~K. and Liddell, T.~M. (2018).
\newblock The {Bayesian} new statistics: Hypothesis testing, estimation,
  meta-analysis, and power analysis from a {Bayesian} perspective.
\newblock \emph{Psychonomic Bulletin \& Review} 25, 178--206.
\newblock \doi{10.3758/s13423-016-1221-4}
\bibAnnoteFile{Kruschke2018}

\bibitem[{Kurysheva et~al.(2023)Kurysheva, van Rijen, Stolte, and
  Dilaver}]{Kurysheva2023}
Kurysheva, A., van Rijen, H. V.~M., Stolte, C., and Dilaver, G. (2023).
\newblock Validity, acceptability, and procedural issues of selection methods
  for graduate study admissions in the fields of science, technology,
  engineering, and mathematics: A mapping review.
\newblock \emph{International Journal of STEM Education} 10, 55.
\newblock \doi{10.1186/s40594-023-00445-4}
\bibAnnoteFile{Kurysheva2023}

\bibitem[{Lara-L{\'o}pez et~al.(2026)Lara-L{\'o}pez, Rebollido,
  Vidal-Garc{\'\i}a, Rouco~Escorial, Berlanas, Garc{\'\i}a-Bernete
  et~al.}]{LaraLopez2026}
Lara-L{\'o}pez, M.~A., Rebollido, I., Vidal-Garc{\'\i}a, A., Rouco~Escorial,
  A., Berlanas, S.~R., Garc{\'\i}a-Bernete, I., et~al. (2026).
\newblock Well-being and career instability across genders in the spanish
  astronomical society.
\newblock \emph{Nat. Astron.} 10, 196--201.
\newblock \doi{10.1038/s41550-026-02784-y}
\bibAnnoteFile{LaraLopez2026}

\bibitem[{Lerchenmueller and Sorenson(2018)}]{LerchenmuellerSorenson2018}
Lerchenmueller, M.~J. and Sorenson, O. (2018).
\newblock The gender gap in early career transitions in the life sciences.
\newblock \emph{Res. Policy} 47, 1007--1017.
\newblock \doi{10.1016/j.respol.2018.02.009}
\bibAnnoteFile{LerchenmuellerSorenson2018}

\bibitem[{Levesque et~al.(2015)Levesque, Bezanson, and Tremblay}]{Levesque2015}
Levesque, E.~M., Bezanson, R., and Tremblay, G.~R. (2015).
\newblock Physics gre scores of prize postdoctoral fellows in astronomy.
\newblock \emph{arXiv} 1512, 03709.
\newblock \doi{10.48550/arXiv.1512.03709}
\bibAnnoteFile{Levesque2015}

\bibitem[{Lincoln et~al.(2012)Lincoln, Pincus, Kimmel, and Leboy}]{Lincoln2012}
Lincoln, A.~E., Pincus, S., Kimmel, L., and Leboy, P.~S. (2012).
\newblock The matilda effect in science: awards and prizes in the us, 1990s and
  2000s.
\newblock \emph{Soc. Stud. Sci.} 42, 307--320.
\newblock \doi{10.1177/0306312711435830}
\bibAnnoteFile{Lincoln2012}

\bibitem[{Ly et~al.(2016)Ly, Verhagen, and Wagenmakers}]{Ly2016}
Ly, A., Verhagen, J., and Wagenmakers, E.-J. (2016).
\newblock Harold jeffreys's default bayes factor hypothesis tests: Explanation,
  extension, and application in psychology.
\newblock \emph{J. Math. Psychol.} 72, 19--32.
\newblock \doi{10.1016/j.jmp.2015.06.004}
\bibAnnoteFile{Ly2016}

\bibitem[{Makowski et~al.(2019)Makowski, Ben-Shachar, and
  L{\"u}decke}]{Makowski2019}
Makowski, D., Ben-Shachar, M.~S., and L{\"u}decke, D. (2019).
\newblock {bayestestR}: Describing effects and their uncertainty, existence and
  significance within the bayesian framework.
\newblock \emph{J. Open Source Softw.} 4, 1541.
\newblock \doi{10.21105/joss.01541}
\bibAnnoteFile{Makowski2019}

\bibitem[{Miller and Stassun(2014)}]{MillerStassun2014}
Miller, C. and Stassun, K. (2014).
\newblock A test that fails.
\newblock \emph{Nature} 510, 303--304.
\newblock \doi{10.1038/nj7504-303a}
\bibAnnoteFile{MillerStassun2014}

\bibitem[{Miller et~al.(2019)Miller, Zwickl, Posselt, Silvestrini, and
  Hodapp}]{Miller2019}
Miller, C.~W., Zwickl, B.~M., Posselt, J.~R., Silvestrini, R.~T., and Hodapp,
  T. (2019).
\newblock Typical physics {Ph.D.} admissions criteria limit access to
  underrepresented groups but fail to predict doctoral completion.
\newblock \emph{Science Advances} 5, eaat7550.
\newblock \doi{10.1126/sciadv.aat7550}
\bibAnnoteFile{Miller2019}

\bibitem[{Moneta-Koehler et~al.(2017)Moneta-Koehler, Brown, Petrie, Evans, and
  Chalkley}]{MonetaKoehler2017}
Moneta-Koehler, L., Brown, A.~M., Petrie, K.~A., Evans, B.~J., and Chalkley, R.
  (2017).
\newblock The limitations of the {GRE} in predicting success in biomedical
  graduate school.
\newblock \emph{PLOS ONE} 12, e0166742.
\newblock \doi{10.1371/journal.pone.0166742}
\bibAnnoteFile{MonetaKoehler2017}

\bibitem[{Morey and Rouder(2024)}]{MoreyRouder2024}
[Dataset] Morey, R.~D. and Rouder, J.~N. (2024).
\newblock {BayesFactor}: Computation of bayes factors for common designs.
\newblock R package version 0.9.12-4.7
\bibAnnoteFile{MoreyRouder2024}

\bibitem[{Moss-Racusin et~al.(2012)Moss-Racusin, Dovidio, Brescoll, Graham, and
  Handelsman}]{MossRacusin2012}
Moss-Racusin, C.~A., Dovidio, J.~F., Brescoll, V.~L., Graham, M.~J., and
  Handelsman, J. (2012).
\newblock Science faculty’s subtle gender biases favor male students.
\newblock \emph{Proc. Natl Acad. Sci. USA} 109, 16474--16479.
\newblock \doi{10.1073/pnas.1211286109}
\bibAnnoteFile{MossRacusin2012}

\bibitem[{Niederle and Vesterlund(2007)}]{Niederle2007}
Niederle, M. and Vesterlund, L. (2007).
\newblock Do women shy away from competition? do men compete too much?
\newblock \emph{Q. J. Econ.} 122, 1067--1101.
\newblock \doi{10.1162/qjec.122.3.1067}
\bibAnnoteFile{Niederle2007}

\bibitem[{{OECD}(2023)}]{OECD2023}
{OECD} (2023).
\newblock \emph{Promoting diverse career pathways for doctoral and postdoctoral
  researchers}.
\newblock Tech. Rep. 158, OECD Publishing, Paris.
\newblock \doi{10.1787/dc21227a-en}
\bibAnnoteFile{OECD2023}

\bibitem[{Posselt et~al.(2019)Posselt, Hernandez, Cochran, and
  Miller}]{Posselt2019}
Posselt, J.~R., Hernandez, T.~E., Cochran, G.~L., and Miller, C.~W. (2019).
\newblock Metrics first, diversity later? making the short list and getting
  admitted to {Physics PhD} programs.
\newblock \emph{Journal of Women and Minorities in Science and Engineering} 25,
  283--306.
\newblock \doi{10.1615/JWomenMinorScienEng.2019027863}
\bibAnnoteFile{Posselt2019}

\bibitem[{Rubin(1981)}]{Rubin1981}
Rubin, D.~B. (1981).
\newblock The bayesian bootstrap.
\newblock \emph{The Annals of Statistics} 9, 130--134.
\newblock \doi{10.1214/aos/1176345338}
\bibAnnoteFile{Rubin1981}

\bibitem[{Verostek et~al.(2021)Verostek, Miller, and Zwickl}]{Verostek2021}
Verostek, M., Miller, C.~W., and Zwickl, B.~M. (2021).
\newblock Analyzing admissions metrics as predictors of graduate {GPA} and
  whether graduate {GPA} mediates {Ph.D.} completion.
\newblock \emph{Physical Review Physics Education Research} 17, 020115.
\newblock \doi{10.1103/PhysRevPhysEducRes.17.020115}
\bibAnnoteFile{Verostek2021}

\bibitem[{Wenner{\aa}s and Wold(1997)}]{Wenneras1997}
Wenner{\aa}s, C. and Wold, A. (1997).
\newblock Nepotism and sexism in peer-review.
\newblock \emph{Nature} 387, 341--343.
\newblock \doi{10.1038/387341a0}
\bibAnnoteFile{Wenneras1997}

\bibitem[{Wijnen et~al.(2021)Wijnen, Massen, and Kret}]{Wijnen2021}
Wijnen, M.~N., Massen, J. J.~M., and Kret, M.~E. (2021).
\newblock Gender bias in the allocation of student grants.
\newblock \emph{Scientometrics} 126, 5477--5488.
\newblock \doi{10.1007/s11192-021-03985-0}
\bibAnnoteFile{Wijnen2021}

\bibitem[{Witteman et~al.(2019)Witteman, Hendricks, Straus, and
  Tannenbaum}]{Witteman2019}
Witteman, H.~O., Hendricks, M., Straus, S., and Tannenbaum, C. (2019).
\newblock Are gender gaps due to evaluations of the applicant or the science? a
  natural experiment at a national funding agency.
\newblock \emph{Lancet} 393, 531--540.
\newblock \doi{10.1016/S0140-6736(18)32611-4}
\bibAnnoteFile{Witteman2019}

\bibitem[{Woo et~al.(2023)Woo, LeBreton, Keith, and Tay}]{Woo2023}
Woo, S.~E., LeBreton, J.~M., Keith, M.~G., and Tay, L. (2023).
\newblock Bias, fairness, and validity in graduate-school admissions: A
  psychometric perspective.
\newblock \emph{Perspectives on Psychological Science} 18, 3--31.
\newblock \doi{10.1177/17456916211055374}
\bibAnnoteFile{Woo2023}

\bibitem[{Xu(2016)}]{Xu2016}
Xu, Y.~J. (2016).
\newblock Aspirations and application for graduate education: gender
  differences in low-participation stem disciplines.
\newblock \emph{Res. High. Educ.} 57, 913--942.
\newblock \doi{10.1007/s11162-016-9411-5}
\bibAnnoteFile{Xu2016}

\end{thebibliography}
\end{document}